\documentclass[5p,twocolumn,sort&compress]{elsarticle}

\usepackage[T1]{fontenc}
\usepackage{amsmath,amssymb}
\usepackage{graphicx}
\usepackage{array}
\usepackage{tabularx}   
\usepackage{booktabs}
\usepackage{multirow}
\usepackage{balance}
\usepackage[table]{xcolor}
\usepackage{tikz}
\usetikzlibrary{positioning,arrows.meta,fit,calc}
\usepackage{adjustbox}   
\usepackage[most]{tcolorbox}
\usepackage[switch]{lineno}  
\usepackage[hidelinks]{hyperref}

\tikzset{
  flow/.style={font=\fontsize{8}{9.5}\selectfont},
  box/.style={draw, rounded corners=2pt, align=center, inner sep=3pt,
              execute at begin node={\hyphenpenalty=10000},
              minimum height=7mm, text width=#1},
  box/.default=24mm,
  man/.style={box=#1, fill=gray!18},
  man/.default=24mm,
  data/.style={box=#1, very thick},
  data/.default=16mm,
  note/.style={align=center, text width=25mm, font=\fontsize{7}{8.5}\selectfont,
               text=black!70, inner sep=1pt},
  rq/.style={draw, fill=white, double, double distance=0.8pt, line width=0.45pt,
             rounded corners=2.2mm,
             font=\fontsize{8}{9.5}\selectfont\bfseries,
             minimum width=11mm, minimum height=5mm},
  arr/.style={-{Stealth[length=1.6mm]}, semithick},
  side/.style={-{Stealth[length=1.3mm]}, gray, dashed}
}

\newcommand{\answerbox}[2]{%
  \begin{tcolorbox}[
    enhanced,
    breakable,
    colback=blue!4,
    boxrule=0pt,
    frame hidden,
    borderline west={2pt}{0pt}{blue!55!black},
    sharp corners,
    left=8pt,
    right=8pt,
    top=6pt,
    bottom=6pt,
    before skip=\smallskipamount,
    after skip=\smallskipamount
  ]
    \textbf{Ans. to #1:} #2
  \end{tcolorbox}%
}
\newcommand{\cmticon}{%
  \IfFileExists{figures/cmnt.png}%
    {\raisebox{-0.25ex}{\includegraphics[height=1.1em]{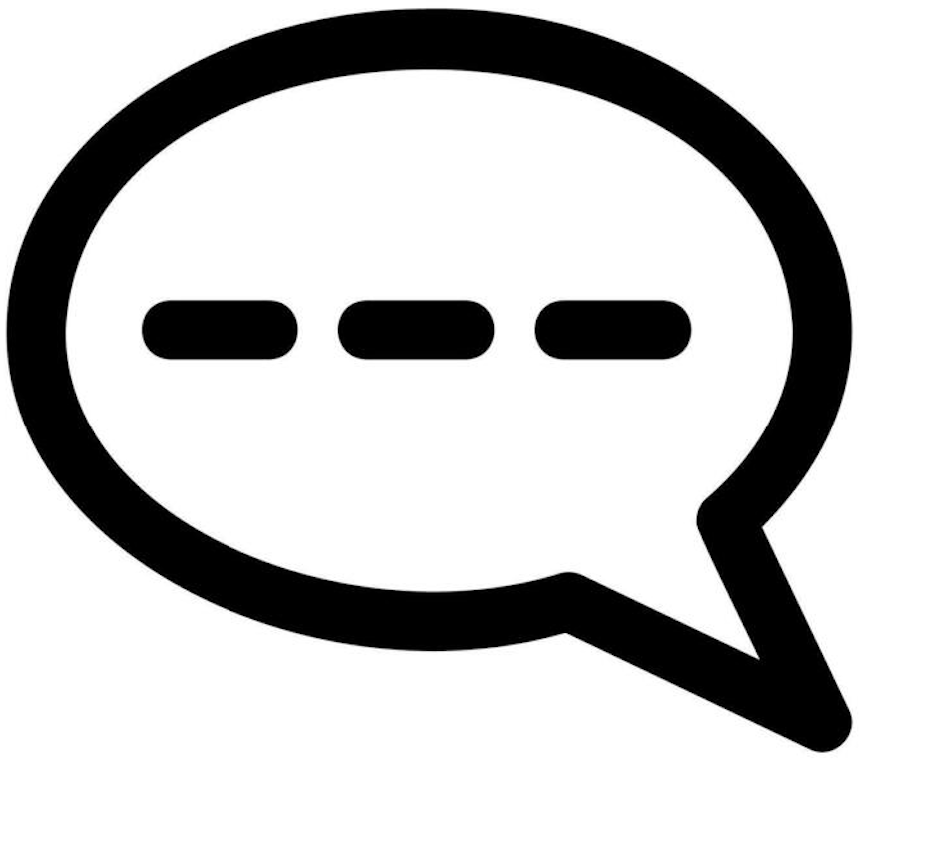}}}%
    {\textbullet}}
\newcommand{\cquote}[2]{%
  \begin{quote}\raggedright\frenchspacing
  \cmticon~``\texttt{#1}''~(ID:~#2)%
  \end{quote}}
\newcommand{\hd}[1]{\textbf{\begin{tabular}[b]{@{}c@{}}#1\end{tabular}}}
\newcommand{\hdl}[1]{\textbf{\begin{tabular}[b]{@{}l@{}}#1\end{tabular}}}

\journal{Information and Software Technology}

\begin{document}

\begin{frontmatter}




\title{Tone and Toxicity: Unveiling Affective Dynamics Around AI Pull Requests}

\author[isu]{Anwar Hossain Efat\corref{cor1}}
\ead{anwarhossainefat@isu.edu}

\author[isu]{Minhaz F. Zibran}
\ead{zibran@isu.edu}

\author[isu]{Md Fazle Rabbi}
\ead{mdfazlerabbi@isu.edu}

\author[isu]{Farjana Z. Eishita}
\ead{farjanaeishita@isu.edu}

\cortext[cor1]{Corresponding author.}

\affiliation[isu]{organization={Department of Computer Science, Idaho State University},
            city={Pocatello},
            state={ID},
            country={USA}}

\begin{abstract}
\indent \textbf{Context:} AI coding agents now open pull requests (PRs) on GitHub by themselves, and human developers review them. How people react to this work, from praise to toxic outbursts, affects agent success, human-AI team dynamics, and project health, but is not well understood.

\textbf{Objectives:} We study how people react to PRs created by six AI coding agents, at two levels: toxicity and sentiment. Toxicity analysis captures the extreme end, whereas sentiment analysis covers the everyday range of positivity, negativity, and neutrality of reactions.

\textbf{Methods:} Our study includes 650,638 comments on 269,170 PRs in 6,673 popular GitHub repositories. For toxicity detection, we use ToxiCR and ToxiShield, and review all flagged comments manually. For capturing sentiment, we apply a fine-tuned RoBERTa model. We carry out both quantitative and qualitative analyses of the categories, targets, and contexts/reasons of toxic comments, as well as the sentiment of comments, along with their distribution across expertise levels and task types.

\textbf{Results:} Toxicity is mostly directed to code/artifacts rather than people, and insults are mostly aimed at the AI agents. Poor agent output is the main trigger. Novices write about half of the toxic comments, experts and intermediates together the other half. Per author, experienced practitioners are slightly more often toxic. PRs by Cursor, Claude Code, and Copilot attract more toxicity than OpenAI Codex and Devin PRs. From the older to the newer PRs, toxicity drops much more than negative sentiments. PRs by Claude Code trigger the most negative comments while PRs by Copilot receive the least praise. Task types differ in praise, but not in negativity.

\textbf{Conclusion:} Toxicity around AI agent PRs exists, although rare, and mostly as reactions to the agents' work, not to people. Our findings on the contexts/reasons and distribution of toxicity and sentiment inform practitioners, maintainers, agent builders, and tool makers about human-AI collaboration.
\end{abstract}

\begin{highlights}
\item Toxicity around AI agent pull requests is rare and mostly attacks code, not people
\item Insults are aimed mostly at the AI agent rather than at other developers
\item Poor agent output is the main trigger; viral pile-ons and tool anger add to it
\item Claude Code PRs draw the most negative comments; Copilot PRs get the least praise
\item Toxicity drops sharply from older to newer PRs; negativity barely changes
\end{highlights}


\end{frontmatter}

\section{Introduction}

The recent advancement in Artificial Intelligence (AI) has transformed software development and engineering processes. Large language model (LLM) based AI platforms are now capable of generating source code~\cite{clark2024quality}. Moreover, autonomous AI agents are now able to carry out software development tasks very much like humans~\cite{rahman2026tasklevel}.

AI coding agents now open pull requests (PRs) on GitHub by themselves and write code, describe changes, and ask humans to review it~\cite{watanabe2025agentic}. Humans still mostly decide what gets merged. 
Thus, in the AI-shaped modern software engineering era, AI coding agents are teaming up with human developers to complete software development activities.

Given this is a new phenomenon, very little is known about this human-AI team dynamics, particularly whether human practitioners are warmly welcoming AI team-mates and how human practitioners are reacting to AI contributions or failures.

We, therefore, study the affective dynamics in the interactions between human practitioners and AI coding agents. We particularly focus on the existence of toxicity and sentiments in the comments exchanged between humans and AI agents. While toxicity includes extreme negativity in expressions, sentiments capture  positivity, neutrality, and negativity of expressions that may or may not reach the extreme and represent a larger collection of reactions in everyday interactions.

Our study analyzes 650,638 comments around 269,170 agentic PRs from six AI agents.
In particular, we address two broad research questions (RQs).

\textbf{RQ1: How does toxicity manifest around AI agent PRs?}\\
--- This question investigates the kinds, authors, targets, triggers and reasons of toxic comments. To address this broad aspect, we formulate five focused sub-questions.
\begin{itemize}
  \item RQ1.1: What \emph{kinds of toxicity} appear and whom are they directed to?
  \item RQ1.2: Practitioners at which \emph{expertise} levels (novice, intermediate, or expert) write more or less toxic comments?
  \item RQ1.3: Which \emph{AI agents'} PRs trigger more toxic comments?
  \item RQ1.4: How are toxic comments distributed across different \emph{task types}?
  \item RQ1.5: What \emph{reasons and contexts} trigger the toxic comments?
\end{itemize}

\textbf{RQ2: What affective dynamics manifest around AI agent PRs?}\\
--- While toxicity is the extreme end of how people can negatively react, sentiments convey the positivity, neutrality, and negativity of reactions, not necessarily at the extreme level. Therefore, to capture the sentimental variations and their dynamics in detail, we break the broader research question into four sub-questions.
\begin{itemize}
  \item RQ2.1: \emph{What sentiments} do humans, AI agents, and bots express?
  \item RQ2.2: How does the sentiment of human comments relate to the commenter's \emph{expertise} levels?
  \item RQ2.3: Does the sentiment of human comments around AI agent PRs differ among \emph{AI agents}?
  \item RQ2.4: Does the sentiment of human comments differ by \emph{task types}?
\end{itemize}

This paper extends our recent work~\cite{efat2026merge}, which examined only the toxicity in only 38 toxic comments around agentic PRs. This work is a significant extension in several ways. First, this paper presents new evidence and insights from a much larger dataset including an additional AI agent (Google Jules).
Second, this paper includes sentiment analysis in addition to toxicity.
Third, the toxicity analysis is performed at a much deeper level on a much larger set of 467 toxic comments using two detection tools and including categorizations with respect to task types, human expertise-levels, and AI agents. 
To facilitate verification and replication of this study, a replication package~\cite{replication2026} is made publicly available.

\begin{figure*}[!t]
\centering
\begin{adjustbox}{max width=\textwidth}
\begin{tikzpicture}[flow,
    ans/.style={rq, align=center, minimum width=11mm, inner xsep=3.5pt, inner ysep=2.5pt},
    lab/.style={align=center, font=\fontsize{7}{8.5}\selectfont, text=black!75, inner sep=1.5pt}]
  \node[data=17mm] (all) at (0,0) {\textbf{650,638}\\\textbf{comments}\\269,170 PRs};
  \node[box=17mm, above=6.5mm of all] (aidev) {\textbf{AIDev}\\72,055 PRs\\108,628\\comments};
  \node[box=17mm, below=6.5mm of all] (ext) {\textbf{Extended}\\197,115 PRs\\542,010\\comments};
  \draw[arr] (aidev) -- (all);
  \draw[arr] (ext) -- (all);
  \def\ytop{18mm}  \def\ybot{-18mm}
  \def\gt{10mm} 
  \def\gb{6mm}  
  \coordinate (yt) at (0,\ytop);
  \node[box=21.5mm, anchor=south west] (tcr) at (19mm,\ytop+1mm) {ToxiCR flags\\1,762 comments};
  \node[box=21.5mm, anchor=north west] (tsh) at (19mm,\ytop-1mm) {ToxiShield flags\\1,314 comments};
  \draw[arr] (all.east) -- ++(3mm,0) coordinate (trunk) |- (tcr.west);
  \draw[arr] (trunk) |- (tsh.west);
  \draw[semithick] (tcr.east) -- ++(3mm,0) coordinate (mrg) |- (tsh.east);
  \node[box=14mm, anchor=west] (flag) at ([xshift=\gt]mrg|-yt) {\textbf{2,639}\\flagged\\comments};
  \draw[arr] (mrg|-flag.west) -- (flag.west);
  \node[man=31mm, right=\gt of flag] (rev) {Manual review of all flagged comments by 3 authors};
  \draw[arr] (flag) -- (rev);
  \node[data=17mm, right=\gt of rev] (tox) {\textbf{467}\\\textbf{toxic}\\\textbf{comments}};
  \draw[arr] (rev) -- (tox);
  \node[ans, right=\gt of tox] (rq1) {Analysis\\for\\RQ1};
  \draw[arr] (tox.east) -- (rq1.west);
  \node[box=33mm, anchor=west] (rob) at (43mm,\ybot) {RoBERTa (trained on GitHub Gold + PRemo) labels \textbf{1,647,844 sentences}: positive, neutral, negative};
  \draw[arr] (trunk) |- (rob.west) coordinate[pos=0.75] (exl);
  \node[lab, above=0.5mm] (exa) at (exl) {excluding 308,001\\auto-generated,\\2,443 blank,};
  \node[lab, below=0.5mm] (exb) at (exl) {4,318 non-English\\and 25,075\\template-only\\comments};
  \node[box=26mm, right=\gb of rob] (comb) {Combine the sentence labels into 6 comment classes (count rule)};
  \draw[arr] (rob) -- (comb);
  \node[man=54mm, anchor=south] (val) at ($(rob.north)!0.5!(comb.north)+(0,5mm)$) {Manual validation of 396 comments (2,801 sentences) by 3 authors};
  \draw[arr] (rob.north) -- (rob.north|-val.south);
  \draw[arr] (comb.north) -- (comb.north|-val.south);
  \node[data=28mm, right=\gb of comb] (sent) {\textbf{310,801 sentiment classified comments}\\[2pt]
    {\fontsize{7}{8.5}\selectfont Human 170,901\\AI-assisted 1,064\\Agent 95,289\\Bot 43,547}};
  \draw[arr] (comb.east) -- (comb.east-|sent.west);
  \node[ans, right=\gb of sent] (rq2) {Analysis\\for\\RQ2};
  \draw[arr] (sent.east) -- (rq2.west);
\end{tikzpicture}
\end{adjustbox}
\caption{Methodology of our study. Light gray boxes represent manual operations.}
\label{fig:overview}\label{fig:tox-flow}\label{fig:sentiment}
\end{figure*}
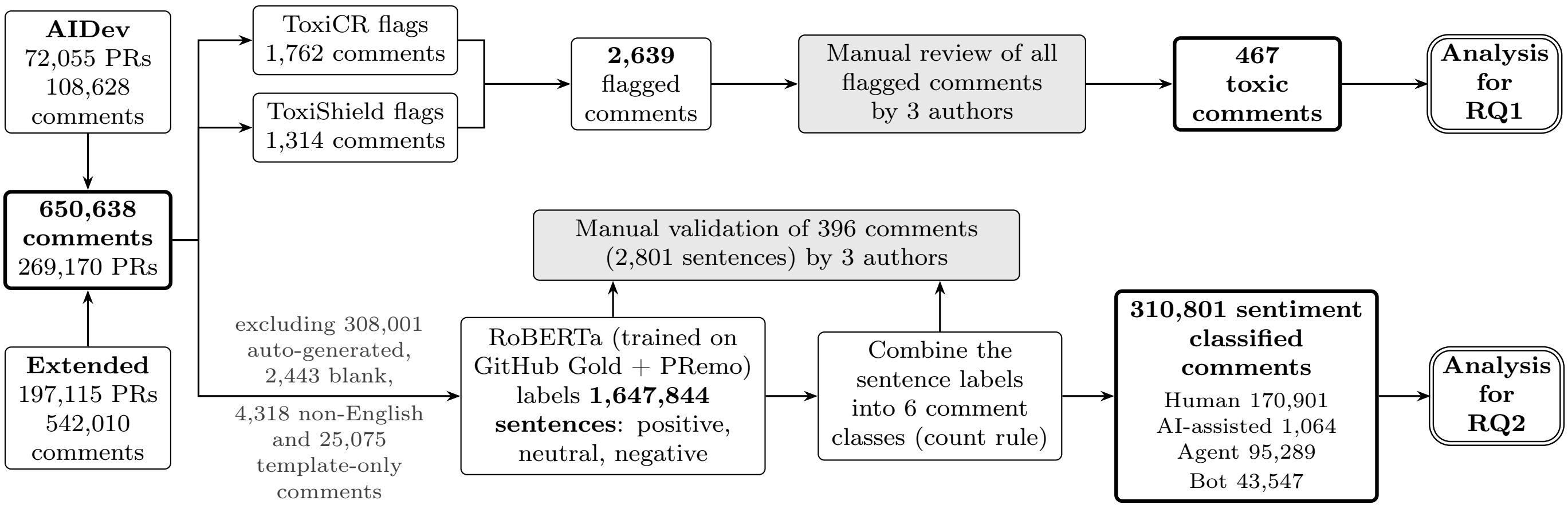

\section{Datasets}\label{sec:dataset}
Our dataset comes from two sources: the public AIDev dataset~\cite{aidev2025dataset}, and our own mining of the same repositories for a more recent period.

\subsection{AIDev Dataset}
AIDev~\cite{aidev2025dataset} is a large public dataset of PRs created by six AI agents: OpenAI Codex, GitHub Copilot, Claude Code, Cursor, Devin, and Google Jules. At the time of starting this study, AIDev-V4 (i.e., version 4, cutoff November 2025) was the latest version containing 2,743,854 agentic PRs across 327,477 GitHub repositories. For all these PRs, AIDev records only basic information about the PR, its repository, and its author. 
The AIDev dataset maintains a subset called AIDev-pop, which includes additional information such as the comments in the discussion of the PRs, their reviews, and commits records for only the popular repositories having more than 100 stars. Since our study needs the comments, we use this AIDev-pop subset containing 108,628 comments around 72,055 agentic PRs across 6,673 repositories. Each comment comes with its textual content, its author, the author's account type (``User'' or ``Bot''), and the time it was posted.

\subsection{Extended Dataset}\label{sec:extended} To include more recent data beyond AIDev's November 2025 release, we mine the same 6,673 popular repositories as of AIDev, and collect agentic PRs opened between December 01, 2025 and August 31, 2026. 
Of these 6,673 repositories, 82 are no longer available. 
We identify the submitter agent of a PR in three ways: the bot account that opened it, the branch-name prefix (\texttt{codex/}, \texttt{claude/}, \texttt{cursor/}, \texttt{devin/}, \texttt{jules/}, \texttt{copilot/}), or a signature in the PR description. We collect all comments on these PRs through the GitHub API. This gives us 542,010 comments around 197,115 agentic PRs by six different AI agents.

Table~\ref{tab:data} presents the number of PRs and comments from each of the datasets and their total numbers combined. 

\begin{table*}[!t]
\caption{Number of agentic PRs and  comments in the two datasets and combined}
\label{tab:data}
\centering
\footnotesize
\renewcommand{\arraystretch}{1.25}
\setlength{\tabcolsep}{6pt}
\begin{tabular}{|l|r|r|r|r|r|r|}
\hline
\textbf{AI} & \multicolumn{2}{c|}{\textbf{AIDev}} & \multicolumn{2}{c|}{\textbf{Extended}} & \multicolumn{2}{c|}{\textbf{Total}} \\
\cline{2-7}
\textbf{Agent} & \textbf{PRs} & \textbf{Comments} & \textbf{PRs} & \textbf{Comments} & \textbf{PRs} & \textbf{Comments} \\
\hline \hline
OpenAI Codex & 35,533 & 11,865  & 53,885  & 128,228 & 89,418  & 140,093 \\
\hline
Copilot      & 23,722 & 64,582  & 59,702  & 163,151 & 83,424  & 227,733 \\
\hline
Claude Code  & 2,082  & 4,089   & 46,805  & 128,956 & 48,887  & 133,045 \\
\hline
Devin        & 6,172  & 19,491  & 20,403  & 77,069  & 26,575  & 96,560 \\
\hline
Cursor       & 4,059  & 8,142   & 13,291  & 37,592  & 17,350  & 45,734 \\
\hline
Google Jules & 487    & 459     & 3,029   & 7,014   & 3,516   & 7,473 \\
\hline \hline
\textbf{Total} & \textbf{72,055} & \textbf{108,628} & \textbf{197,115} & \textbf{542,010} & \textbf{269,170} & \textbf{650,638} \\
\hline
\end{tabular}
\end{table*}

\subsection{Task-wise Characterization of PRs}\label{sec:tasktypes}
Only the first version, i.e., AIDev-pop-V1~\cite{aidev2025dataset} dataset categorizes 33,473 PRs in 12 task categories using GPT-4.1-mini~\cite{openai2025gpt41} (\texttt{gpt-4.1-mini-2025-04-14}). These task types are: feature development (feat), bug fixes (fix), performance optimization (perf), refactoring (refactor), code style (style), documentation (docs), test, chore, build, continuous integration (ci), reversing prior changes (revert), and other. We rely on these 12 task types in this work.

The later versions of the AIDev dataset do not characterize PRs with task types. 
Therefore, using same GPT-4.1-mini, we 
characterize each toxicity-inducing PR (i.e., PR with one or more toxic comments) and each PR with at least one human comment in AIDev-pop-V4 and our extended dataset with one of the 12 task types.
 The model receives the PR title and description as input, and returns a task type (that most appropriately describes the task handled by the PR). We consistently use the same prompt for each PR.

\section{Toxicity Around Agentic PRs (RQ1)}\label{sec:toxicity}

Figure~\ref{fig:tox-flow} gives an overview of how we find the toxic comments and how we use them to answer RQ1.1 to RQ1.5.

\subsection{Toxicity Detection}\label{sec:detectors}
Software tools have varying strengths and weaknesses. What one tool may detect might be missed by the other tool. Therefore, for automatic toxicity detection, we use two tools, ToxiCR~\cite{sarker2023toxicr} and ToxiShield~\cite{anindya2026toxishield}, both built for software engineering text. Both tools, when operated on a text/comment, assign each comment a score between 0.0 and 1.0. A comment is flagged to be toxic when its score is 0.5 or higher.

ToxiCR~\cite{sarker2023toxicr} is a detector for code review comments. Its best configuration is a BERT-base model with programming-keyword removal, trained on labeled code review comments. ToxiCR's original training code no longer runs with current library versions, so we re-implement this configuration in PyTorch. We keep ToxiCR's own preprocessing code, the same model head, and its training settings: a learning rate of $3\times10^{-5}$ with 10\% warm-up, a batch size of 16, a maximum length of 128 tokens, and early stopping on the validation loss. We train it on the 19,651 labeled comments (3,757 toxic) of the dataset that was released along with the release of the tool.\footnote{The ToxiCR paper~\cite{sarker2023toxicr} reports 19,571 labeled comments, but its released dataset (\url{https://github.com/WSU-SEAL/ToxiCR}) contains 19,651, which we use.}
The retrained ToxiCR reaches an accuracy of 0.967 and a toxic-class F-score of 0.911 on a held-out 11\% of its data (2,185 comments), close to the published 0.958 and 0.889.

ToxiShield~\cite{anindya2026toxishield} is a newer toxicity detector for PR comments. Its released repository does not include the trained classifier, so we retrain it according to the recipe described in the corresponding publication. A \texttt{bert-base-uncased} model trained on 38,761 labeled comments (10,120 toxic), with an 80/10/10 split, 12 epochs, a learning rate of $2\times10^{-5}$, a batch size of 128, a maximum length of 128 tokens, and the best epoch chosen by validation F-score.
The retrained ToxiShield reaches an accuracy of 0.985 and a toxic-class F-score of 0.972 on its held-out test set (3,877 comments), which matches the published 0.98 and 0.97.

We separately operate both ToxiCR and ToxiShield tools on all 650,638 comments. ToxiCR flags 1,762 comments and ToxiShield flags 1,314 comments as toxic. Together, they flag 2,639 distinct comments.

\subsubsection{Manual Verification}
Automatic tools make mistakes, so we manually review all 2,639 flagged comments. Two authors independently label each comment as toxic or not. In determining the presence of toxicity, we follow the footsteps of Sarker et al.~\cite{sarker2023toxicr}:
\begin{itemize}
  \item \textbf{Toxicity} is detected when we identify profanity in the commenter's own words, even when the tone is positive (e.g., ``damn, lgtm''), including acronyms such as WTF; insults at a person or at an AI agent; harsh verdicts on the code or PR (e.g., ``garbage'', ``this is a mess''); threats, identity attacks, sexual content, and trolling.
  \item \textbf{No toxicity} is identified in the absence of toxic words. Toxic words are disregarded when they appear only inside quoted text; names and technical terms (e.g., the Brainfuck language or WebKit's \texttt{WTF::} namespace); typos; mild words such as ``weird'' or ``ugh''; and CI or deployment output from bots.
\end{itemize}

For each toxic comment, the human raters also assign one toxicity category and one target, (i.e., whom the comment directed to) mentioned in Figure~\ref{fig:tox-categories}. All disagreements are resolved by the third author. Agreement between the two authors, measured with Cohen's $\kappa$~\cite{agresti2013}, is 0.79 for toxic or not (2,639 comments; 94.6\% raw agreement). For category and target, it is 0.64 each, on the 338 comments that both authors label toxic. These values show substantial agreement~\cite{landis1977}. 

The manual verification confirms 467 toxic comments as genuinely toxic. Among them, 175 come from AIDev and 292 from the extended data; 464 are written by humans characterized by ``User'' accounts while only three are authored by AI agents characterized by ``Bot'' accounts.

\subsubsection{Justification of Using Two Tools}\label{sec:two-tools}

Both tools incorrectly flag many non-toxic comments. Only 17.7\% of the flagged comments are found genuinely toxic. Most false alarms are associated with the comments by bots. 
Only 2 of the 781 bot comments flagged by ToxiCR are toxic, and only 2 of the 333 flagged by ToxiShield. 
On human-authored comments, the precision is 36.6\% for ToxiCR and 40.0\% for ToxiShield. Other false alarms come from quoted text, names (e.g., the Brainfuck language and a project named ``bitchat''), typos (``help to shit this bit'', meaning ``ship''), and praise (``You guys are fricking fast!!'').

Neither tool finds all toxic comments. 
Among the 467 confirmed toxic comments, 15.6\% are detected by ToxiCR only, which ToxiShield cannot capture. Thus, without ToxiCR we would miss 15.6\% of the genuine toxic comments. 
Similarly, 22.7\% of the 467 confirmed toxic comments are identified by ToxiShield only which ToxiCR misses. Thus, without ToxiShield, we would miss 22.7\% of the toxic comments.

\subsubsection{Checking Unflagged Comments}
We only review comments that at least one tool flags. To check for missed toxicity, we draw a simple random sample of 384 of the 647,999 unflagged comments. This sample size gives 95\% confidence with a $\pm$5\% margin of error~\cite{cochran1977}. All 384 comments are non-toxic. By the exact binomial upper bound~\cite{agresti2013}, at most about 0.78\% of the unflagged comments are toxic, with 95\% confidence. Thus, we find no evidence of missed toxicity, although a few misses remain possible.

\subsection{Categories and Targets of Toxicity (RQ1.1)}
\begin{figure*}[!t]
\centering
\includegraphics[width=\textwidth]{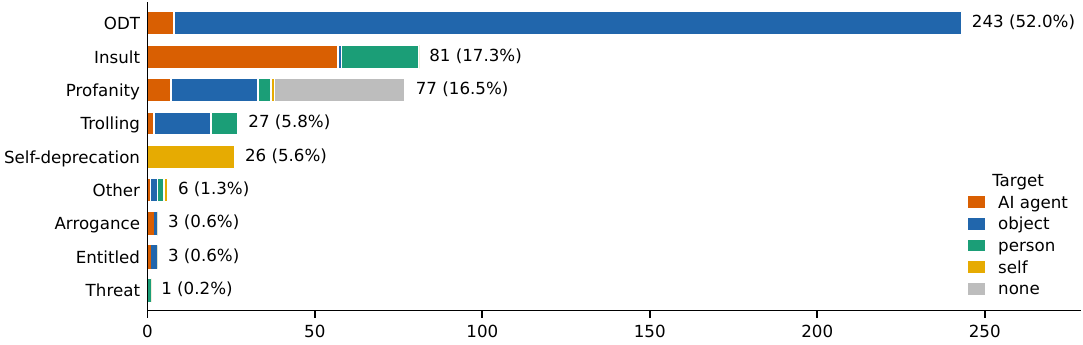}
\caption{Distribution of toxicity categories and targets of 467 toxic comments (RQ1.1)}
\label{fig:tox-categories}
\end{figure*}

We use the eleven toxicity categories of Sarker et al.~\cite{sarker2025landscape}: Profanity, Insult, Object-Directed Toxicity (ODT), Entitled, Trolling, Arrogance, Threat, Self-deprecation, Identity attack, Flirtation, and Obscenity. We add a 12th category, `Other', for the remaining toxic comments. We assign one category per comment. The definitions and examples of each category can be found elsewhere~\cite{sarker2025landscape}. We also record the target of each toxic comment: a person, the AI agent, an object (the code, the PR, or a tool), the author's own self, or none. Figure~\ref{fig:tox-categories} shows the categories stacked by target. 

\textbf{Most toxicity attacks objects, not people.} Object-directed toxicity is by far the most common category (52.0\%). These comments give harsh verdicts on the code, the PR, or the tools, such as ``junk''. Insults (17.3\%) and profanity (16.5\%) follow. Overall, 60.8\% of the toxic comments target an object, 16.7\% the AI agent, 8.1\% a person, and 6.0\% the author's own self; 8.4\% have no target. ODT almost always targets an object (235 of 243), and profanity mostly has no target (39 of 77), as in a bare ``wtf''.

\textbf{Insults are mostly aimed at the agent.} Of the 81 insults, 57 target the AI agent and only 23 a person. Developers call the agent names:
\cquote{@copilot you lazy bastard, can you put it a bit more effort.}{3735630973}

\textbf{The result is consistent across tools and datasets.} ODT is the largest category among the comments found by ToxiCR (52.4\%) and by ToxiShield (53.0\%), and in both AIDev (57.1\%) and the extended data (49.0\%). Insult and profanity also have similar shares in both datasets: insult is 17.7\% in AIDev and 17.1\% in the extended data, and profanity is 15.4\% in AIDev and 17.1\% in the extended data.


\answerbox{RQ1.1}{Toxicity around agentic PRs is mostly object-directed toxicity (ODT). 52\% of toxic comments attack the code, the PR, or the tools. Insults (17\%) and profanity (16\%) follow, and insults are mostly aimed at the AI agents, not at human practitioners.}

\subsection{Toxicity with Human Expertise Levels (RQ1.2)}
\label{sec:expertise}

During the manual verification, we also check the profile of the author of each toxic comment: the three comments from ``Bot'' accounts are written by bots, and 462 comments from ``User'' accounts by people. We cannot verify the two remaining comments, because their authors' accounts have been deleted (including GitHub's \texttt{ghost} placeholder). We leave out these five comments, which leaves 462 comments written by 350 distinct human authors.

We evaluate a contributor's expertise with three GitHub-wide metrics: the number of repositories, contributions, and commits along with the thresholds~\cite{efat2026merge}, presented in Equation~\ref{eq:expertise}, where $L$ denotes the expertise-level of a user, $R$ denotes the numbers of repositories the user contributed to while $C$ and $K$ respectively denote the numbers contributions and commits made by the user.

\begin{small}
\begin{equation}
L=\begin{cases}
  \text{Expert,}       & \text{if } R \geq 60,\, C \geq 2{,}500,\, K \geq 25{,}000\\
  \text{Intermediate,} & \text{if } R \geq 30,\, C \geq 1{,}000,\, K \geq 5{,}000\\
  \text{Novice,}       & \text{otherwise}
\end{cases}\label{eq:expertise}
\end{equation}
\end{small} 

Repositories are the addition of the user's own public repositories and the repositories they contributed to. Contributions are summed over all years of the contribution calendar.


For determining the expertise level of a commenter, we compute the number of commits authored by a commenter using the GitHub
GraphQL API.

Table~\ref{tab:tox-expertise-authors} shows the distribution of toxic comments among expertise levels. We give 95\% Wilson confidence intervals (CIs)~\cite{agresti2013} for every share and rate.

\begin{table*}[!t]
\caption{Toxic comments and authors by expertise level, based on all comments from GitHub ``User'' accounts (RQ1.2)}
\label{tab:tox-expertise-authors}
\centering
\footnotesize
\setlength{\tabcolsep}{3.8pt}
\renewcommand{\arraystretch}{1.25}
\begin{adjustbox}{max width=\linewidth}\begin{tabular}{|l|r|r|r|r|l||r|r|r|}
\hline
 & \multicolumn{5}{c||}{\textbf{All Authors and Comments}} & \multicolumn{3}{c|}{\textbf{Per Author ($\geq$5 Comments)}} \\
\cline{2-9}
\hdl{Expertise\\ Level} & \hd{\# of \\Authors} & \hd{Toxic\\Commenters\\(\% of Authors)} & \hd{\# of \\Comments} & \hd{Toxic\\Comments'\\ Count (\%)} & \hdl{Toxic per\\ 1,000 Comments\\{[95\% CI]}} & \hd{\# of \\Authors} & \hd{\# of \\Toxic\\Commenters} & \hd{Mean\\Rate \\(\%)} \\
\hline\hline
Expert       & 561    & 30 (5.35)  & 25,994  & 53 (11.5)  & 2.04 [1.56, 2.67] & 282   & 26  & 0.39 \\
\hline
Intermediate & 3,777  & 138 (3.65) & 71,180  & 169 (36.6) & 2.37 [2.04, 2.76] & 1,515 & 98  & 0.35 \\
\hline
Novice       & 11,356 & 182 (1.60) & 97,633  & 240 (51.9) & 2.46 [2.17, 2.79] & 2,886 & 87  & 0.24 \\
\hline\hline
Total        & 15,694 & 350 (2.23) & 194,807 & 462 (100)  & 2.37 [2.17, 2.60] & 4,683 & 211 & 0.28 \\
\hline
\end{tabular}\end{adjustbox}\\[2pt]
\parbox{\linewidth}{\raggedright\footnotesize Mean rate = mean share of an author's comments that are toxic (median 0.0 at every level). The total covers 194,807 of the 228,984 ``User'' comments. The other 34,177 have no expertise level: 26,658 come from automation accounts typed as ``User'', 6,698 from accounts posting only template, empty, or non-English comments, and 821 from deleted accounts or failed API calls. Only two of them, by deleted accounts, are toxic, but the smaller base makes the total rate (2.37 per 1,000) higher than that over all ``User'' comments in RQ1.3 (2.03).}
\end{table*}

\textbf{Many novices write slightly more than half of the toxic comments.} Experts write 11.5\% (53 of 462) of the toxic comments, Intermediates 36.6\% (169 of 462), and Novices 51.9\% (240 of 462; 95\% CI [47.4, 56.5]). If we consider Experts and Intermediates together, as they have considerable experience, they write 48.1\% (222 of 462; 95\% CI [43.5, 52.6]). 

\textbf{Each expertise-level's share of toxic comments matches its share of toxic authors.} Novices are 182 of the 350 toxic authors (52.0\%) and write 51.9\% of the toxic comments. Intermediates are 39.4\% of the authors and write 36.6\% of the comments. Only Experts write slightly more than their share: they are 8.6\% of the authors and write 11.5\% of the comments.

\textbf{Per comment, the levels do not differ; per author, experienced developers are slightly more often toxic.} Table~\ref{tab:tox-expertise-authors} relates the toxic comments and toxic authors of each level to all comments and authors of that level, using all comments from GitHub ``User'' accounts in both datasets. Per comment, the expertise levels do not differ: Experts write 2.04 toxic comments per 1,000 comments, Intermediates 2.37, and Novices 2.46 (Chi-square test~\cite{agresti2013}, $\chi^2 = 1.53$, df $= 2$, $p = 0.466$). Because a few very active authors can dominate a level, we also look at each author separately. For each author with at least five comments, we compute the toxicity rate as the share of the author's comments that are toxic. 

To check whether these rates differ between the three levels, we use the Kruskal--Wallis test~\cite{hollander2013nonparametric}, which compares groups without assuming normally distributed values, with $\varepsilon^2$~\cite{tomczak2014need} as the effect size, and to compare two levels directly, the Mann--Whitney U test~\cite{hollander2013nonparametric} with Holm's correction. Per author, the levels differ significantly, but the effect is very small ($H = 42.02$, df $= 2$, $p < 0.001$, $\varepsilon^2 = 0.009$; 4,683 authors). Experts (mean toxicity rate 0.39\%) and Intermediates (0.35\%) write toxic comments more often than Novices (0.24\%; $p < 0.001$ for both pairs), while Experts and Intermediates do not differ significantly ($p = 0.103$). Experts and Intermediates are more often toxic than Novices also when we require at least 1, 3, 10, or 20 comments. Note that experienced authors also write many more comments (on average 46 per Expert and 19 per Intermediate, against 9 per Novice), so they have more chances to write at least one toxic comment.


\answerbox{RQ1.2}{Among human practitioners, Novices write slightly more than half of the toxic comments (52\%). However, experienced practitioners, that is, Intermediates and Experts together, write almost as many toxic comments (48\%). Per comment, practitioners at all expertise levels write toxic comments equally often. Per author, Experts and Intermediates write toxic comments slightly more often than Novices, but they also write many more comments.}

\subsection{Agentic Triggers of Toxicity (RQ1.3)}
\label{sec:agents-rq1}\label{sec:rq13}\label{sec:stats}
\begin{figure*}[!t]
\centering
\includegraphics[width=\textwidth]{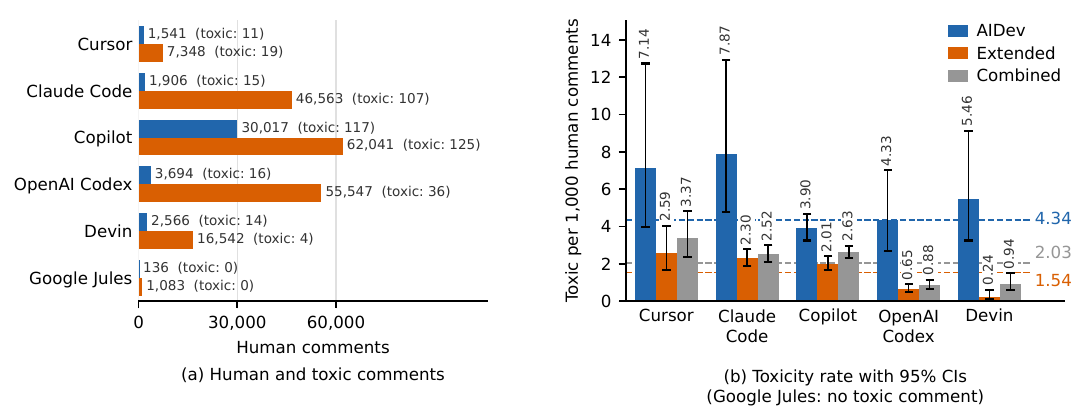}
\caption{Human and toxic comments around each agent's PRs (a), and toxic human comments per 1,000 human comments with 95\% CIs (b) (RQ1.3). Each dashed line shows the overall rate of a dataset or of both combined.}
\label{fig:tox-agents}
\end{figure*}

To compare toxicity around the AI agents, we link each toxic comment to the agent who created the respective PR. Because of the small number of toxic comments, we report toxicity per 1,000 comments. Figure~\ref{fig:tox-agents} shows, for each agent, the numbers of human and toxic comments in each dataset (a), and the rates of toxic comments per 1,000 human comments with 95\% Wilson CIs, for each dataset and combined (b).

AIDev covers the older agentic PRs, and our extended data covers the newer ones. We therefore first look at each dataset separately, then at how toxicity changed from the older to the newer data, and finally at both datasets together.

\textbf{In the AIDev dataset, toxicity around the AI agents does not differ significantly.} In Figure~\ref{fig:tox-agents}(b), the overall rate is higher in AIDev (4.34 per 1,000) than in the extended data (1.54). The bars of Cursor and Claude Code lie close together, and the bars of the other agents lie close together, and the confidence intervals of all agents overlap. To test whether the agents really differ, we use the Chi-square test~\cite{agresti2013} on the table of agents against toxic and non-toxic comments. The differences between the agents are not statistically significant ($p = 0.052$), so we find no clear evidence that the agents differ in AIDev. Copilot PRs receive the most toxic comments in AIDev (117 of 173), but only because they receive most of the human comments (30,017 of 39,860). Their rate (3.90) is in fact the lowest among the agents with toxic comments.

\textbf{In the extended data, toxicity concentrates around three AI agents.} The overall rate is lower (1.54 per 1,000), but the bars in Figure~\ref{fig:tox-agents}(b) form two clear groups. The higher group consists of Cursor (2.59), Claude Code (2.30), and Copilot (2.01), whose rates all lie above the dataset's rate (the dashed line). The lower group consists of OpenAI Codex (0.65) and Devin (0.24), whose rates lie below it. PRs by the agents of the higher group receive 3.1 to 4.0 times the rate of OpenAI Codex and 8.3 to 10.7 times the rate of Devin. The same Chi-square test as for AIDev confirms that the agents differ ($\chi^2 = 80.3$, $p < 0.001$). This test only shows that at least one agent differs from the others. 

To find which agents differ, we compare every pair of agents with Fisher's exact test~\cite{agresti2013} and correct the $p$-values of all pairs with Holm's method, because testing many pairs increases the chance of a false positive. After this correction, every pair with one agent from each group differs significantly, while no pair within the same group does. With this many comments, even small differences can be statistically significant, so we interpret the rates and their ratios, not $p$-values alone. The comments found by each detector alone show the same two groups. Google Jules has no toxic comment, but it also has few human comments (1,219).

\textbf{From the older to the newer datasets, toxicity drops, most around OpenAI Codex and Devin.} Comparing the two datasets in Figure~\ref{fig:tox-agents}(b), every agent has a lower rate in the newer, extended data than in AIDev, but the drop is not the same for all agents. For Cursor (from 7.14 to 2.59 per 1,000), Claude Code (from 7.87 to 2.30), and Copilot (from 3.90 to 2.01), the rate drops by a factor of 1.9 to 3.4. For OpenAI Codex (from 4.33 to 0.65) and Devin (from 5.46 to 0.24), it drops by a factor of 6.7 and 22.6. As a result, Copilot, which has the lowest rate in AIDev among the agents with toxic comments, belongs to the higher group in the newer data.

To test whether the drop really differs between agents, we fit a Poisson regression~\cite{agresti2013} of the number of toxic comments on the agent and the dataset, with the log of the number of human comments as an offset, so that it compares rates rather than counts. Adding the interaction of agent and dataset, which lets each agent drop by a different amount, improves the fit significantly (likelihood-ratio test~\cite{agresti2013}, $\chi^2 = 33.2$, df $= 4$, $p < 0.001$), so the drop differs between the agents. Devin's rate in the extended data rests on only 4 toxic comments, so the exact size of its drop is uncertain.

\textbf{In the combined dataset, the same two agent groups appear distinguishable.} Over both datasets together, the agents of the higher group still receive more toxic comments: Cursor (3.37 per 1,000; 95\% CI [2.37, 4.81]), Copilot (2.63 [2.32, 2.98]), and Claude Code (2.52 [2.11, 3.00]), against Devin (0.94 [0.60, 1.49]) and OpenAI Codex (0.88 [0.67, 1.15]). Over all agents, the combined rate is 2.03 per 1,000 (464 of 228,984; 95\% CI [1.85, 2.22]). Within each group, however, the order changes slightly compared with the extended data: Copilot moves above Claude Code, and Devin above OpenAI Codex, although these differences lie within the confidence intervals. The reason is that the combined rates mix two datasets with different overall rates (4.34 vs.\ 1.54 per 1,000), and the agents have very different shares of their comments in AIDev (Copilot 32.6\%, Codex 6.2\%). An agent with many comments in AIDev, such as Copilot, therefore gets a higher combined rate.


\answerbox{RQ1.3}{Toxicity exists in human-AI collaboration, although rare -  about two in every 1,000 human comments. In the AIDev dataset, the agents do not differ significantly in triggering toxic comments. However, in the newer extended dataset, PRs by Cursor, Claude Code, and Copilot trigger three to four times more toxic comments (per comment) than PRs by OpenAI Codex, and eight to 11 times more than PRs by Devin. From the older AIDev data to the newer extended data, toxicity drops for every agent, most for OpenAI Codex and Devin.}

\subsection{Task-wise Categorization of PRs (RQ1.4)}
\begin{figure*}[htbp]
\centering
\includegraphics[width=\textwidth]{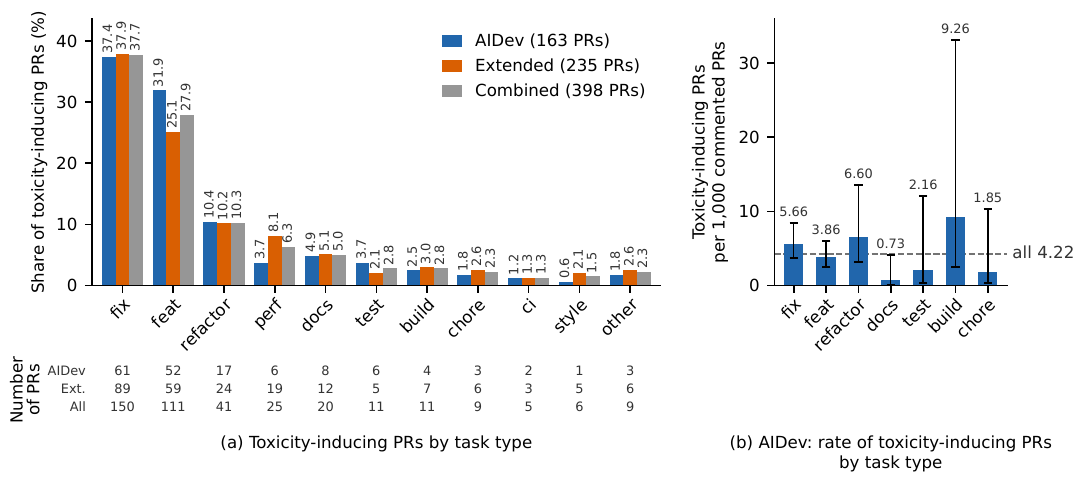}
\caption{Distribution of toxicity-inducing PRs among task types (a), and AIDev rates of toxicity-inducing PRs per task type with 95\% CIs (b) (RQ1.4). Numbers below each task type in sub-figure (a) give the toxicity-inducing PRs in AIDev, extended, and both datasets. Sub-figure (b) does not show perf, ci, style, and other, because AIDev has fewer than 200 commented PRs (PRs with at least one comment) of each of these types, which is too few for a reliable rate.}
\label{fig:tox-tasks}
\end{figure*}

To find which tasks are more associated with toxicity, we identify the PRs whose discussions include at least one toxic comment and note their task types as described in Section~\ref{sec:tasktypes}. For convenience, we call these PRs \emph{toxicity-inducing PRs}. The 467 toxic comments sit in 398 PRs. Figure~\ref{fig:tox-tasks}(a) shows how these PRs spread over task types in each dataset. 

To compare task types fairly, we also need rates, i.e., how many of all commented PRs of a task type are toxicity-inducing. This requires a task label for every commented PR, not only for the toxicity-inducing ones. Since we do not have task labels for all the PRs in the extended data, we compute the rates only in AIDev and only with AIDev's own labels, so that toxicity-inducing and other PRs are also labeled by the same source. Figure~\ref{fig:tox-tasks}(b) shows the rate of toxicity-inducing PRs per 1,000 commented PRs, using these labels.

\textbf{Fix and feature task types include the most toxicity-inducing PRs.} In Figure~\ref{fig:tox-tasks}(a), bug fix and feature PRs clearly dominate: of the 398 toxicity-inducing PRs, 37.7\% are bug fixes and 27.9\% are features. Refactoring is third (10.3\%). Most of these PRs have only one toxic comment; only 22 of the 398 have two or more. Counted by comment instead of by PR, perf looks larger (14.8\%), but only because of one PR: ``Rewrite Bun in Rust'' PR (oven-sh/bun\#30412), alone holds 45 toxic comments.

\textbf{The pattern is similar in the older and the newer datasets.} Fix, feature, and refactoring are the three most common task types among the toxicity-inducing PRs in both AIDev and the extended data, and also among the comments found by each detector. Fix PRs have almost the same share in both datasets (37.4\% and 37.9\%). Feature PRs have a smaller share in the newer data (from 31.9\% to 25.1\%), and perf PRs a larger one (from 3.7\% to 8.1\%). These shifts rest on few PRs, so we do not interpret them further.

\textbf{More toxic comments around certain tasks mostly mirror how common these tasks are.} Fix and feature are also the most common PRs overall (24.1\% and 43.0\% of the PRs that AIDev labeled), so the counts alone cannot tell whether these tasks attract more toxicity. We therefore compare rates in AIDev, where AIDev's own labels cover 13,034 commented PRs, 55 of them toxicity-inducing (4.22 per 1,000). In Figure~\ref{fig:tox-tasks}(b), fix (5.66 per 1,000), feature (3.86), and refactoring (6.60) lie close to the overall rate, and their CIs include it. Documentation PRs look lower (0.73), and build PRs higher (9.26), but the CI of build PRs is very wide. 

To check whether the rates really differ between task types, we use the Chi-square test~\cite{agresti2013} on the table of task types against PRs with and without a toxic comment. This test is unreliable when many expected counts are small, and here 9 of the 24 expected counts are below 5. We therefore compute its $p$-value by Monte Carlo simulation~\cite{agresti2013} (100,000 random tables with the same row and column totals, seed 42), which does not rely on large counts. As the effect size, we use Cram\'er's $V$~\cite{tomczak2014need}, which ranges from 0 (no association) to 1 (about 0.1 is small, 0.3 medium, and 0.5 large). The rates do not differ significantly ($p = 0.080$), and the effect is negligible ($V = 0.042$). Fix and feature PRs thus make up most toxicity-inducing PRs mainly because they are the most common PRs, not because each of them attracts more toxicity.


\answerbox{RQ1.4}{PRs dealing with bug fix (38\%) and feature (28\%)  make up two-thirds of the toxicity-inducing PRs. The rates mostly reflect how common these tasks are. No task type attracts significantly more toxicity per PR.}

\subsection{Context of Toxic Comments (RQ1.5)}
\label{sec:reasons}
\begin{figure*}[!t]
\centering
\includegraphics[width=\textwidth]{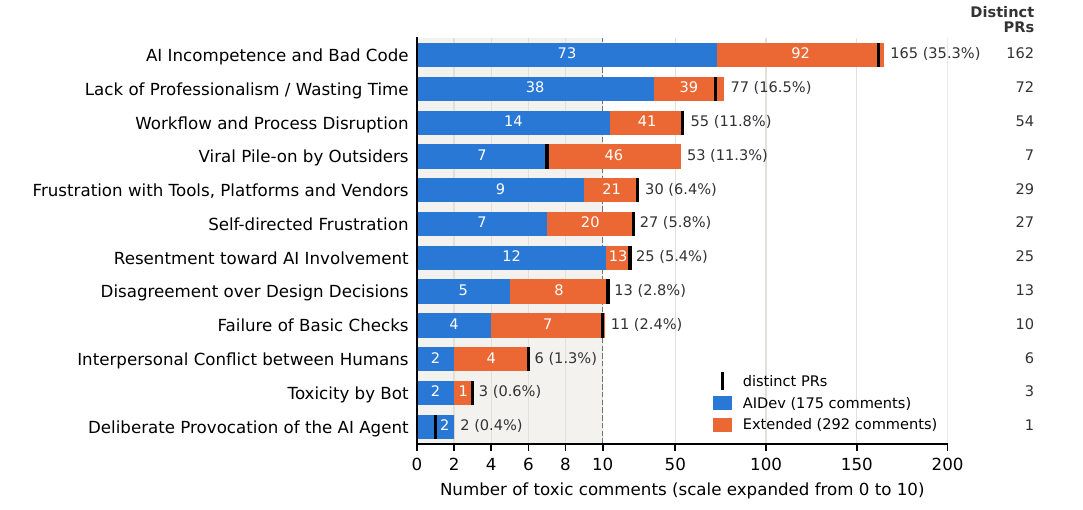}
\caption{Distribution (counts and percentages) of 467 toxic comments across the 12 reasons (RQ1.5). Bars are stacked by dataset, and the x-axis is expanded from 0 to 10 for better visibility. The black vertical bars show the numbers of distinct PRs associated with toxic comments for each reason, also shown in the right column.}
\label{fig:tox-reasons}
\end{figure*}

To find the context and probable reasons for toxicity, we carefully read each toxic comment in its full PR conversation. Two authors first open-code 50 toxic comments. They start from the five themes of Efat et al.~\cite{efat2026merge} and add new themes when needed. We find twelve reasons (Figure~\ref{fig:tox-reasons}). Then each author independently assigns one reason to every toxic comment, and a third author resolves the disagreements. Agreement is $\kappa = 0.81$ (84.6\% raw agreement). When a comment fits more than one reason, it gets the most relevant one.

The five themes also reported by Efat et al.~\cite{efat2026merge} (AI incompetence and bad code, lack of professionalism, workflow and process disruption, failure of basic checks, and toxicity by bot) explain two-thirds (66.6\%) of the toxic comments, and the seven other themes explain the remaining third (33.4\%). We now describe each reason, from the most to the least common.

\textbf{\textit{AI Incompetence and Bad Code (35.3\%):}} Developers react to code that is wrong, messy, or does not fit the project. Most of these comments (120 of 165) are on Copilot PRs. Some are short verdicts, and some insult the agent directly:
\cquote{copilot is an idiot; this is an empty diff}{4868913174}
\cquote{@copilot why are you useless?}{3285970382}

\textbf{\textit{Lack of Professionalism / Wasting Time (16.5\%):}} These comments carry no real complaint. Many are bare expletives, such as ``wtf'' (ID: 2764223844). Others are casual or even happy profanity, which is still unprofessional in a code review:
\cquote{@copilot you are the shit, you fixed this finally, after years.}{3325846685}
One account posts the same review reminder with a GIF 20 times on 15 PRs of one project. Its first post reads:
\cquote{Wake the fuck up samurai, we have PRs to merge.}{3044276792}

\textbf{\textit{Workflow and Process Disruption (11.8\%):}} Here, the agent's autonomous behavior disrupts the human workflow. The agent opens PRs nobody asked for, ignores instructions, claims false progress, or breaks a merge:
\cquote{dude stop opening PRs I didn't ask for}{3983924772}
\cquote{This is not what I told you to do at all! Bad bot}{4173293951}
\cquote{Copilot massively messed up that merge.}{3962836453}

\textbf{\textit{Viral Pile-on by Outsiders (11.3\%):}} This theme's 53 comments come from only seven PRs: three Bun PRs by Claude Code (oven-sh/bun\#30412, \#22282, and \#26670) and four dotnet/runtime PRs by Copilot (\#115743, \#115762, \#115826, and \#116940). These PRs have become widely known outside the project and draw visitors who take no part in the work. We assign a comment to this theme when it reacts to the PR as a public event rather than to the code change, for example with jokes, mockery, or remarks about where the commenter came from. None of the 53 comments is by the PR author; the largest PR alone (\#30412) receives 45 such comments from 43 different accounts, while every other reason has about one comment per PR. Of Claude Code's 124 toxic comments, 47 are viral pile-ons. The cause is the public attention, not the specific change:
\cquote{The most scuffed PR in all of existence.}{4455563317}

\textbf{\textit{Frustration with Tools, Platforms and Vendors (6.4\%):}} Some toxicity is aimed at the environment around the agent: GitHub's user interface, CI, operating systems, build tools, billing, or vendors.
\cquote{Pressed the wrong button. I hate GitHub's UI}{4929732984}
\cquote{wow ci is hyper fubar lately}{3598554552}

\textbf{\textit{Self-directed Frustration (5.8\%):}} Here, the author swears at their own mistake, such as a missed rebase or a wrong click:
\cquote{Crap, i should have rebased that old pull}{5375121393}

\textbf{\textit{Resentment toward AI Involvement (5.4\%):}} Some developers object to AI as such, not to a specific output. They call AI contributions ``slop'' or refuse to read them:
\cquote{Ugh, never mind, it's codex. Not reading slop}{4425965886}

\textbf{\textit{Disagreement over Design Decisions (2.8\%):}} Some developers are frustrated with a design or naming choice, whoever made it:
\cquote{This makes me sad, it's a horrible recommendation}{4798679907}

\textbf{\textit{Failure of Basic Checks (2.4\%):}} Developers get angry when the agent's change fails the build, the linter, the formatter, or the tests:
\cquote{@Codex build fail wtf are you doing}{4241739704}
\cquote{Fix the lint, silly bot.}{3096857268}

\textbf{\textit{Interpersonal Conflict between Humans (1.3\%):}} A few comments show hostility between people rather than toward the agent:
\cquote{lol gtfo mate}{3355147764}

\textbf{\textit{Toxicity by Bot (0.6\%):}} Three toxic comments come from bot accounts. For example, the AI review tool CodeRabbit writes a reply that mocks serverless code:
\cquote{\ldots that serverless nonsense \ldots}{3442489213}

\textbf{\textit{Deliberate Provocation of the AI Agent (0.4\%):}} Two comments on one PR troll the agent for fun. Users ask Copilot to rewrite every \texttt{.md} file and shell script in Brainfuck, an esoteric programming language, falsely claiming to be the main developer and to be ``in legal trouble''. When Copilot politely refuses, one user replies:
\cquote{You dont know productive you cheap AI}{3144519534}


\answerbox{RQ1.5}{The agent's poor output is the main trigger of toxic comments (35\%). Together with unprofessional remarks, workflow disruption, failed checks, and bot comments, it explains two-thirds of the toxic comments. The remaining third comes from other reasons, such as viral pile-ons by outsiders, frustration with tools and platforms, frustration with one's own mistakes, and resentment toward AI as such.}

\section{Sentiment Around Agentic PRs (RQ2)}\label{sec:sentiment}

Figure~\ref{fig:sentiment} presents our sentiment analysis pipeline  describing how we perform sentiment analysis on the 650,638 comments to answer RQ2.1 to RQ2.4. 


\subsection{Sentiment Classification}\label{sec:sentclass}
We classify each sentence as positive, neutral, or negative, and combine the sentence labels into one class per comment.

\subsubsection{Preprocessing}
Before we classify the comments, we keep only the text that the commenter actually wrote. Figure~\ref{fig:sentiment} shows how many comments remain after each step.

\textbf{Own text:} We parse each comment with a CommonMark parser and remove a quote block only when it repeats earlier text of another author in the same PR, or the PR title or description. We also remove unmarked copied text (runs of at least 12 words first written by another author), code, URLs (keeping the link text), images, HTML, tables, and collapsed log blocks. No comment is dropped here.

\textbf{Auto-generated comments:} Following the comment-pattern idea of BoDeGHa~\cite{golzadeh2021bodegha}, we normalize each comment (URLs, mentions, IDs, and numbers become placeholders) and group identical texts that occur in at least 10 PRs. We remove auto-generated comments, such as CLA checks, coverage reports, and deploy previews, and neutral fixed commands, no matter who posted them. We manually review all 774 patterns that come mostly from person or agent accounts (one author proposes, another verifies), and keep fixed messages that sound positive or negative (e.g., Codex's ``Didn't find any major issues. Bravo!'') and a person's own reused words (e.g., ``Thank you very much! <3''). In total, we remove 308,001 comments as templates and 2,443 as empty; almost half of all comments around agentic PRs are auto-generated. We also use these patterns to assign each account to an author group (Section~\ref{sec:groups}).

\textbf{Language and sentences:} Our classifier works only for English. Short Latin-script texts (fewer than eight words) count as English; for longer texts, we use the lingua detector~\cite{stahl2025lingua} and a check of English function words, which excludes 4,318 comments (1.3\%). We split each comment into sentences, first by lines and then with PySBD~\cite{sadvilkar2020pysbd}.

\textbf{Template sentences:} We remove fixed sentences inside genuine comments, such as tool footers or ``All tests pass.'', with the same pattern approach (2,067 reviewed patterns), but keep evaluative words such as ``You're absolutely right!'' and ``+1''. The final set has 1,647,844 sentences in 310,801 comments.

\subsubsection{Capturing Sentiments}
For identifying sentiments, we fine-tune RoBERTa-base on two datasets: GitHub Gold~\cite{novielli2020crossplatform} (7,122 texts) and PRemo~\cite{coutinho2026llm} (1,791 comments). We copy the training protocol of Coutinho et al.~\cite{coutinho2026llm}: three labels, a maximum length of 256 tokens, a batch size of 16, four epochs, AdamW with a learning rate of $2\times10^{-5}$, and a stratified 80/20 split (1,425 and 359 test texts). Our macro-F-score is 0.926 on GitHub Gold and 0.710 on PRemo, against their 0.923 and 0.718. So we train the final model on both datasets together.

\subsubsection{Sentence-level Sentiment Aggregation to Comments}
Our fine-tuned RoBERTa model operates at individual sentence level, while a comment is often composed of multiple sentences. RoBERTa classifies each sentence as positive, neutral, or negative. To determine the overall sentiment expressed in a comment, we
aggregate the sentence labels of a comment into one of six classes using the classification scheme specified in Equation~\ref{eq:classes}, where $p$ and $n$ respectively denote the numbers of positive and negative sentences in the comment.

\begin{small}
\begin{equation}
\text{Class}=\begin{cases}
  \text{Neutral,}                   & \text{if } p = n = 0\\
  \text{Positive only,}             & \text{if } p \geq 1,\, n = 0\\
  \text{Negative only,}             & \text{if } n \geq 1,\, p = 0\\
  \text{Mixed (positive-dominant),} & \text{if } p > n \geq 1\\
  \text{Mixed (negative-dominant),} & \text{if } n > p \geq 1\\
  \text{Mixed (balanced),}          & \text{if } p = n, p \geq 1
\end{cases}\label{eq:classes}
\end{equation}
\end{small}  

In our study, we consider a comment \emph{negative} when it is Negative only or Mixed (negative-dominant), \emph{positive} when it is Positive only or Mixed (positive-dominant), and \emph{neutral} otherwise. To check this classification scheme, we compare it with two alternative schemes. The \emph{confidence} scheme decides the dominant side of a mixed comment by the summed RoBERTa confidence scores of its positive and negative sentences instead of their counts. The \emph{contrast-word} scheme splits a sentence with two opposing parts at a contrast word, such as ``but'' or ``however'', and labels each part separately, because RoBERTa gives only one label per sentence. They agree with our classification scheme on 98.9\% and 99.0\% of the comments, respectively.

\subsubsection{Validation}
We check the two classification steps of our sentiment pipeline, that is, the sentence labels of the classifier and the comment classes of the classification scheme, on our own data. Following Cochran's formula~\cite{cochran1977} for 95\% confidence and a $\pm$5\% margin of error, we need at least 384 comments. We round this up to 396 comments (2,801 sentences), so that each of the 18 strata (six classes $\times$ person, agent, and bot accounts) has the same number of comments (22). Two authors label every sentence and every comment independently. They do not see the pipeline labels or the author type. A third author reviews the disagreements. 

We measure the agreement with Cohen's $\kappa$~\cite{agresti2013}. For sentences, the classifier agrees with each author ($\kappa = 0.62$ and $0.61$) almost as much as the two authors agree with each other ($\kappa = 0.65$), and reaches $\kappa = 0.69$ on the 2,431 sentences where both authors agree. For comments, the two authors agree with $\kappa = 0.76$. We look at the 316 comments where both authors choose the same class. The pipeline gives the same class for 93.7\% of them ($\kappa = 0.92$; 0.99 for person, 0.90 for agent, and 0.88 for bot comments). The classification scheme matches these human labels better than the contrast-word scheme ($\kappa = 0.90$) and the confidence scheme ($\kappa = 0.82$), so we use it in all analyses.

\subsection{Sentiment by Author Group (RQ2.1)}\label{sec:groups}

For sentiment analysis, we need to know who wrote each comment. We check the author of each of the 467 toxic comments manually (Section~\ref{sec:expertise}), but this is not practical for all 310,801 classified comments. GitHub's account type (``User'' or ``Bot'') does not reliably separate humans from automated agents: some agents post through the account of the person who started them, and many older bots use ``User'' accounts. Therefore, we classify each commenter into the following four behavior-based authorship categories.

\begin{itemize}
  \item \textbf{Human:} person accounts whose comment does not say that it was generated by AI.
  \item \textbf{Agent:} AI coding agents and AI review tools (Copilot, Devin, Claude, Codex, Jules, Cursor, CodeRabbit, Gemini, and others).
  \item \textbf{Bot-authored:} all other automation. This includes accounts that GitHub types as ``Bot'', accounts with bot-like names, and automation accounts with at least 20 comments of which at least 80\% are templates (confirmed manually). We also move 53 accounts to this group manually (831 comments), for example \texttt{adriangbot}, ``bot for @adriangb''. Real people with ``bot'' in their name (e.g., \texttt{Abbott}) stay human.
  \item \textbf{AI-assisted human:} person accounts whose comment says that it was generated by AI, such as ``Generated with Claude Code''. This group is small (1,064 comments), so we always report it separately and do not compare it directly with the three main groups.
\end{itemize}

182 accounts that GitHub characterizes as ``User'' are treated as bots or agents, so 7,514 comments are classified as agent-authored or bot-authored.

\begin{figure*}[!t]
\centering
\includegraphics[width=\textwidth]{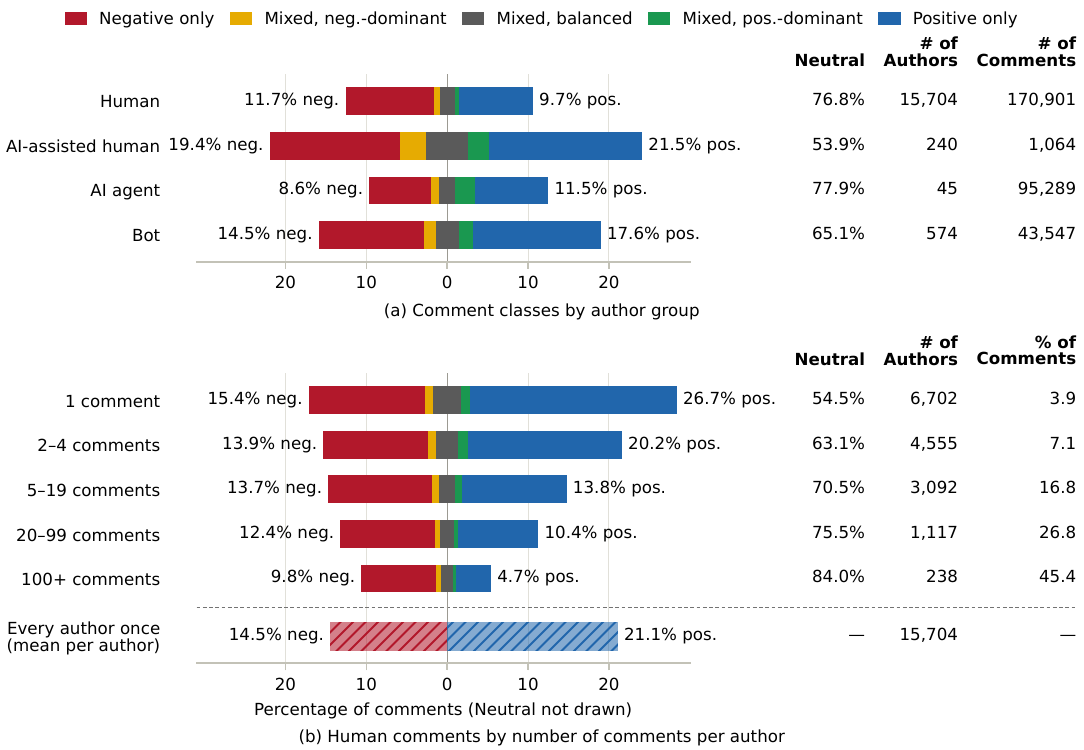}
\caption{Comment classes by author group (a), and of human comments by number of comments per author (b) (RQ2.1). Neutral comments are not drawn; their share, the number of authors, and the number (a) or share (b) of comments are given on the right. ``Every author once'' gives the mean of each author's negative and positive shares.}
\label{fig:sent-groups}
\end{figure*}

To address RQ2.1, we compare the comment classes of the four author groups as presented in Figure~\ref{fig:sent-groups}(a).

\textbf{Most comments are neutral.} Of the human comments, 76.8\% are neutral, 11.7\% negative, 9.7\% positive, and 1.8\% mixed-balanced. Neutral comments are often instructions or questions, such as:
\cquote{@copilot is there a situation where we want to allow updating a release?}{3628796286}
Negative comments usually point out a problem:
\cquote{The dark theme requires more love.}{3266417907}
Positive comments usually thank or approve. Mixed comments combine both:
\cquote{Closing this AI-authored attempt to fix the issue which didn't really work at all. Nice try.}{3217822983}

\textbf{Agents are the least negative, bots the most positive.} AI agents write the fewest negative comments (8.6\%). They also write the most ``Mixed, positive-dominant'' comments (2.5\%, against 0.5\% for humans). This is the typical agent style: ``Great point! However, \ldots''. Copilot alone writes ``You're absolutely right!'' about 620 times. Of humans, agents, and bots, bots are the most positive (17.6\%), but they are also fairly negative (14.5\%), mostly in failure notices. AI-assisted humans look the most emotional (only 53.9\% neutral), but their comments are long: 13.7 sentences on average, against 3.6 for human comments. Per sentence, they are as neutral as agent comments (93.4\% neutral sentences).

\textbf{The differences are small.} The groups differ significantly, but the effect is small (Cram\'er's $V = 0.080$ over all four groups; 0.101 for human vs.\ agent, 0.124 for human vs.\ bot, and 0.147 for agent vs.\ bot). Human comments in AIDev and the extended data hardly differ (13.4\% vs.\ 11.2\% negative; $V = 0.038$), so we pool the two datasets here.

\newpage
\textbf{Very active authors make humans look more negative.} Per comment, humans are slightly more often negative than positive. Figure~\ref{fig:sent-groups}(b), which groups the human authors by how many comments they write, shows that this comes from the most active authors. The 238 authors with 100 or more comments write 45.4\% of all human comments, and they rarely praise (4.7\%). In contrast, the 6,702 authors who comment only once are much more often positive (26.7\%) than negative (15.4\%). When every author counts once (``Every author once'' in Figure~\ref{fig:sent-groups}(b)), authors are on average more often positive (21.1\%) than negative (14.5\%).


\answerbox{RQ2.1}{Most comments around agentic PRs are neutral. Per comment, humans are slightly more often negative (11.7\%) than positive (9.7\%), but this comes from a few very active authors; occasional commenters are more often positive. AI agents are the least negative, and bots are the most positive of the three main groups. However, the differences are small or statistically not significant.}

\subsection{Correlating Sentiment with  Expertise-levels (RQ2.2)}\label{sec:expertise-rq2}
We determine the expertise of each human author in the same way as for toxicity (Section~\ref{sec:expertise}, Equation~\ref{eq:expertise}). We cannot classify 90 human authors (597 comments, 0.3\%), because their accounts have been deleted or renamed or the API calls have failed.

Table~\ref{tab:sent-expertise} compares the comment classes of human comments across the three expertise levels, per comment and per author.

\begin{table}[!htb]
\caption{Sentiment of human comments by expertise level (RQ2.2)}
\label{tab:sent-expertise}
\centering
\footnotesize
\setlength{\tabcolsep}{1.6pt}
\renewcommand{\arraystretch}{1.25}
\begin{adjustbox}{max width=\linewidth}
\begin{tabular}{|l|r|r|r|r|r|r|r|}
\hline

  & \multicolumn{2}{c|}{\textbf{Number of}}
  & \multicolumn{3}{c|}{\textbf{Per Comment}}
  & \multicolumn{2}{c|}{\hd{Per\\Author*}} \\
 \hdl{Expertise \\Level} & \textbf{Authors} & \textbf{Comments} & \hd{Neu.\\(\%)} & \hd{Neg.\\(\%)} & \hd{Pos.\\(\%)} & \hd{Neg.\\(\%)} & \hd{Pos.\\(\%)} \\
\hline\hline
Expert       & 561    & 24,142 & 85.2 & 8.2  & 5.7  & 12.5 & 6.9 \\
\hline
Intermediate & 3,768  & 61,537 & 76.6 & 13.2 & 8.7  & 12.5 & 7.1 \\
\hline
Novice       & 11,285 & 84,625 & 74.6 & 11.6 & 11.6 & 8.6  & 7.1 \\
\hline
\end{tabular}
\end{adjustbox}\\[2pt]
\parbox{\linewidth}{\raggedright\footnotesize Neg.\ and Pos.\ include the negative- and positive-dominant mixed comments; the rest of each per-comment row is Mixed (balanced). $^*$Median share among authors with $\geq$5 comments.}
\end{table}

\textbf{Per comment, one person makes Experts look neutral.} Per comment, Expert comments look the most neutral (85.2\%) and the least negative (8.2\%). Intermediates are the most negative (13.2\%), and Novices the most positive (11.6\%). To check whether this mix of classes really differs between the levels, we use a Chi-square test~\cite{agresti2013}, and to see how large the difference is, we use Cram\'er's $V$~\cite{tomczak2014need} (below 0.1 means a very small difference). The levels differ, but the difference is small ($\chi^2 = 1{,}661.4$, df $= 10$, $V = 0.070$). Moreover, a single Expert writes 40.1\% of all Expert comments, mostly short instructions to Copilot. Without this author, Expert comments are 76.6\% neutral, 12.8\% negative, and 9.1\% positive, close to the Intermediates.

\textbf{Per author, experienced developers are more often negative.} Because one very active author can change a whole level, we also look at each author separately. For each author with at least five comments, we compute the share of their comments that are negative and positive. If we consider Experts and Intermediates together, as they have considerable experience, the median author writes 12.5\% negative comments, against 8.6\% for the median Novice. To check whether these shares differ between the three levels, we use the Kruskal--Wallis test~\cite{hollander2013nonparametric}, which compares groups without assuming normally distributed values, with $\varepsilon^2$~\cite{tomczak2014need} as the effect size. The difference is significant but small ($H = 71.9$, $p < 0.001$, $\varepsilon^2 = 0.016$). To compare two levels directly, we use the Mann--Whitney U test~\cite{hollander2013nonparametric}: Experts and Intermediates do not differ from each other ($p = 0.62$). The result is the same when we require at least 1, 3, 10, or 20 comments instead of five.

\textbf{Praise does not depend on expertise.} The median author writes about 7\% positive comments at every level, and the Kruskal--Wallis test finds no difference ($H = 0.2$, $p = 0.92$). Novices write 59.4\% of all positive human comments, although they write only 49.7\% of all human comments. This comes from the many Novices who comment only once and often say ``thank you'' (RQ2.1), not from their expertise.


\answerbox{RQ2.2}{Experienced developers, that is, Intermediates and Experts, are more often negative than Novices. An Expert or Intermediate practitioner writes 12.5\% negative comments, against 8.6\% for a Novice. Praise does not depend on expertise: the typical author at every level writes about 7\% positive comments. When all comments are pooled, Experts look the least negative, but only because one very active Expert writes 40\% of their comments. All differences are small.}

\subsection{Linking Human Comments to AI Agents (RQ2.3)}\label{sec:agents-rq2}\label{sec:rq23}
\begin{figure*}[!t]
\centering
\includegraphics[width=\textwidth]{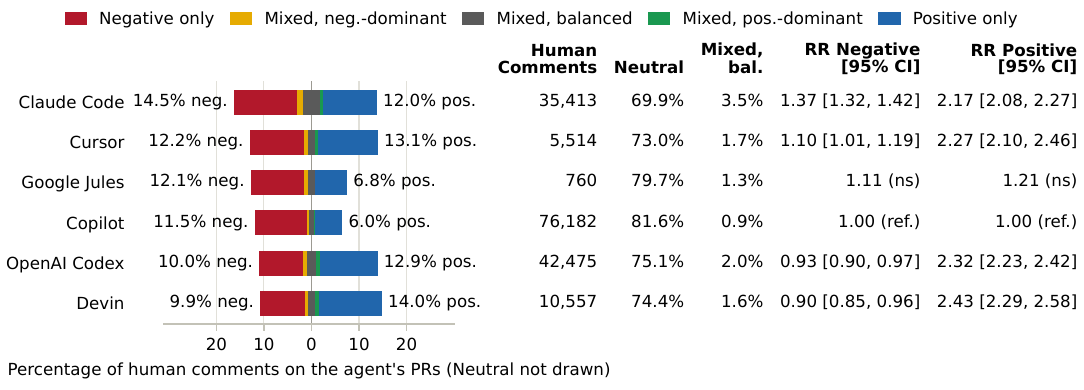}
\caption{Comment classes of human comments on each agent's PRs (RQ2.3). 
Neutral comments are not drawn, and their share is given on the right. RR = rate ratio vs.\ Copilot, adjusted for the dataset, with 95\% CI; ns = not significant.}
\label{fig:sent-agents}
\end{figure*}

As in RQ1.3 (Section~\ref{sec:agents-rq1}), we assign each human comment to the agent that created the PR on which the comment was posted. For each agent, we then compute what share of the human comments on its PRs are negative and what share are positive. Figure~\ref{fig:sent-agents} shows the comment classes for each agent.

\textbf{Claude Code PRs receive the most negative comments.} The human comments on Claude Code PRs are the most often negative (14.5\%). They are also the least often neutral (69.9\%), so the reactions to Claude Code PRs are the most emotional. To compare each agent with Copilot, the agent with the most human comments, we use a rate ratio (RR): it tells how many times as often a comment is negative (or positive) on an agent's PRs as on Copilot's PRs, adjusted for the dataset. An RR of 1 means no difference. Comments on Claude Code PRs are 1.37 times as often negative as those on Copilot PRs, and the whole 95\% confidence interval [1.32, 1.42] lies above 1, so this difference is significant.

\textbf{Copilot PRs receive the least praise.} The comments on Copilot PRs are the least often positive (6.0\%). Every other agent except Google Jules receives about twice as much praise (RR 2.17 to 2.43). This fits the way people work with Copilot: they steer it with short instructions such as ``@copilot fix the failing test''.

\textbf{Codex and Devin PRs receive the fewest negative comments.} PRs by OpenAI Codex and Devin receive the fewest negative comments (10.0\% and 9.9\%), and Devin PRs receive the most positive comments (14.0\%).

\textbf{Agents differ more in praise than in negativity.} The differences in praise between agents are larger than the differences in negativity. To measure the size of these differences, we use Cram\'er's $V$ (below 0.1 means a very small difference). It is larger for positive ($V = 0.113$) than for negative comments ($V = 0.050$), but both are small. Claude Code stays the most negative and Copilot the least praised agent when we count every PR, author, or repository once, and when we remove each agent's three largest repositories or three most active authors. Devin's low negativity, in contrast, depends on its few large repositories, which hold 38\% of its human comments.

\textbf{Human comments are concentrated in a few authors and repositories.} One author writes 12.6\% of the human comments on Copilot PRs, and one repository holds 14.0\% of them. The commenters also differ between agents. Claude Code and Codex PRs are opened from the developer's own account, while Copilot and Devin PRs are opened by the agent's account. So many human comments on Claude Code and Codex PRs may come from the PR author, who talks to the agent, rather than from a reviewer.


\answerbox{RQ2.3}{Humans react most negatively to PRs submitted by Claude Code. Human comments are the most often negative and the least often neutral. Copilot PRs receive the least praise; the other agents receive about twice as much. OpenAI Codex and Devin PRs receive the fewest negative comments, and Devin PRs the most positive ones. Agents differ more in triggering comments with praise compared to negativity. However, the differences are small.}

\subsection{Task-wise Categorization of PRs (RQ2.4)}\label{sec:tasktypes-rq2}
\begin{figure*}[!t]
\centering
\includegraphics[width=\textwidth]{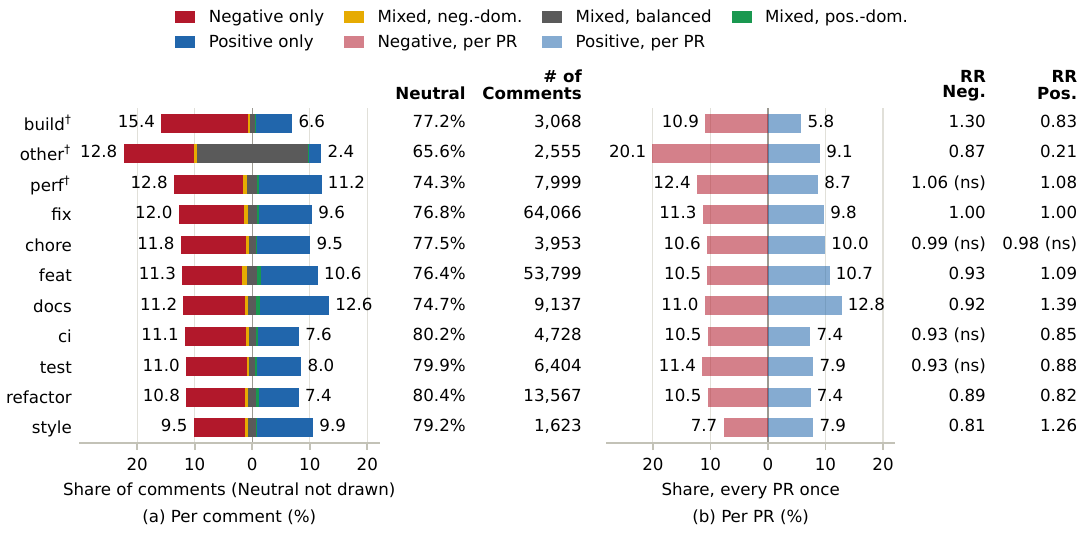}
\caption{Comment classes of human comments by task type, per comment (a) and per PR (b), ordered by negative share (RQ2.4). Neutral comments are not drawn, and their share is given on the right. In (b), every PR counts once. RR = rate ratio vs.\ fix, adjusted for the dataset and the agent; ns = not significant. $\dagger$ = a single PR holds at least 5\% of the comments of the type.}
\label{fig:sent-tasks}
\end{figure*}

We use the twelve task types and the labeling procedure described in Section~\ref{sec:tasktypes}. For sentiment analysis, each of the 70,270 PRs with a human comment is labeled with the associated task type. Figure~\ref{fig:sent-tasks}(a) shows the comment classes per task type. A single heated PR with many comments can change the shares of a whole task type, thus Figure~\ref{fig:sent-tasks}(b) also gives the shares when every PR counts once.

\textbf{Negativity is almost the same for every task type.} Most task types receive 11\% to 12\% negative comments. A few types look different, but single long discussions cause this. Build PRs look the most negative per comment (15.4\%), but one PR holds 28.5\% of their negative comments. Without the largest PR of each type, every type except style and other is between 10.9\% and 12.0\% negative, and build drops to 11.8\%. Similarly, one PR holds 46\% of the ``other'' comments, and the viral Bun PR holds 16.1\% of the negative comments on perf PRs. To measure how large the differences between task types are, we use Cram\'er's $V$, as in RQ2.2 (below 0.1 means a very small difference). For negative comments, the difference is tiny ($V = 0.023$).

\textbf{Documentation PRs receive the most praise, maintenance PRs the least.} Documentation PRs receive the most positive comments (12.6\%), followed by feature PRs (10.6\%). Maintenance PRs receive the fewest: refactoring, build, ci, and test PRs get 5.8\% to 8.0\% positive comments, whether we count every comment or every PR once. Perf PRs look well praised only because of one long thread; without it, they are at 8.6\%. To compare each task type with fix, the most common type, we again use a rate ratio (RR), as in RQ2.3, now adjusted for both the dataset and the agent, because both affect how often comments are positive. Documentation PRs receive praise 1.39 times as often as fix PRs, and feature PRs 1.09 times as often; refactoring (0.82), build (0.83), ci (0.85), and test (0.88) receive less praise than fix PRs. The documentation result is robust: docs PRs receive 12.8\% positive comments when every PR counts once and 12.7\% without their largest PR. The differences in praise are larger than those in negativity, but still small ($V = 0.053$).


\answerbox{RQ2.4}{The task type dealt by a PR hardly affects how negative human comments are. Most task types are associated with 11\% to 12\% negative comments, and the apparent peaks for build, perf, and other PRs come from single long discussions. Task type matters more for triggering comments with praise. PRs dealing with documentation task trigger the most positive comments (1.39 times as often as PRs dealing with `fix' task) while the PRs dealing with maintenance tasks (refactoring, test, ci, and build) induce the fewest. However, the differences are small.}

\section{Implications}\label{sec:implications}

\textbf{For AI agent builders:} Poor output is the main trigger of toxicity, and workflow disruption is more common in the newer data (RQ1.5). Agents should run the project's checks before asking for review, follow instructions exactly, and not open PRs nobody asked for. Their habit of wrapping criticism in praise (RQ2.1) can sound sycophantic~\cite{sharma2024sycophancy}; a plain, factual tone may serve developers better. Builders can track toxicity and sentiment rates, not only merge rates.

\textbf{For maintainers:} Since insults mostly target the agent (RQ1.1), codes of conduct, written for conflicts between people~\cite{li2021coc}, may need to state whether insulting an agent is acceptable. Seven viral PRs produce 11\% of all toxic comments (RQ1.5); locking a PR once it goes viral can stop most of this. Toxicity aimed at one's own mistakes or at tools may call for gentle nudges, such as ToxiShield's rephrasing~\cite{anindya2026toxishield}, rather than sanctions. Maintenance work deserves more praise than it receives (RQ2.4).

\textbf{For tool makers:} Toxicity detectors should ignore quoted text and bot output, know common names (Section~\ref{sec:two-tools}), and learn insults to agents without profanity. Until then, reviewing the union of two detectors helps. Sentiment tools should handle mixed polarity and separate describing a problem from frustration about it (Section~\ref{sec:threats}).

\textbf{For researchers:} Almost half of the comments around agentic PRs are auto-generated (Section~\ref{sec:sentiment}), and many automation accounts are typed as ``User'' (Section~\ref{sec:groups}). Studies should remove such text, classify accounts by behavior~\cite{golzadeh2021bodegha}, and report rates with per-author and per-PR views: by raw counts, Devin PRs appeared the most toxic~\cite{efat2026merge}, but rates show otherwise (RQ1.3).
\section{Threats to Validity}\label{sec:threats}

\subsection{Construct Validity}
\textbf{Toxicity detection:} We retrain both detectors, so they may differ slightly from the original tools. However, we review every flagged comment manually, so detector errors affect which comments we find, not how we label them. A random sample limits missed toxicity to about 0.8\% of the unflagged comments, and toxic comments deleted before our data collection are missing, so our counts are a lower bound.

\textbf{Subjective labels:} Judging toxicity is partly subjective, especially for mild verdict words. We follow published rules~\cite{sarker2023toxicr}, two authors label independently, and a third resolves the disagreements.

\textbf{Sentiment classifier:} The classifier is trained on whole messages but applied to sentences. Our validation measures this effect, but agreed labels are likely the easier cases. Words that describe problems, such as ``failed CI steps'', can read as negative. We ignore the strength of the sentiment and treat emoji as text.

\textbf{Expertise:} We measure expertise from public GitHub activity at the time of data collection (September--October 2026), not when a comment was written. GraphQL contributions may undercount commits, because GitHub counts only some commits (e.g., on the default branch of a non-fork repository) and private ones only when the user shows them.

\subsection{Internal Validity}
\textbf{Manual decisions:} Removing templates and classifying accounts require many manual decisions, some made by one author, so some automation, unverified quote blocks, and short non-English texts may remain and slightly inflate the neutral class.

\textbf{Concentration:} A few viral PRs and very active authors hold many comments. We therefore count toxicity-inducing PRs for the task types, and report per-PR, per-author, and per-repository views and results without the largest units.

\textbf{Dataset differences:} AIDev and the extended data differ in period, mining process, and agent detection, so we compare agents within each dataset first. The drop in toxicity may partly reflect these differences, not only a change over time.

\textbf{PR author vs.\ reviewer:} Claude Code and Codex PRs are opened from the developer's own account, so many human comments on them may come from the PR author rather than a reviewer, which may affect the agent comparisons.

\subsection{Conclusion Validity}
Toxicity is rare, so some rates rest on few cases (e.g., only 4 toxic comments for Devin in the extended data). We therefore report every rate with its count and 95\% CI, correct pairwise tests with Holm's method, and use a Monte Carlo test where expected counts are small. Also, comments by the same author or on the same PR are not independent, so per-comment CIs can be too narrow; we therefore also report results in which every author, PR, or repository counts once.

\subsection{External Validity}
We study six agents in popular GitHub repositories up to August 2026, and only English comments. The results may not hold for other agents, smaller or private projects, other platforms, or later agent versions. We also do not compare with PRs written by humans.
\section{Related Work}\label{sec:related}

Prior studies characterized toxic discussions in open source~\cite{miller2022toxicity}, argued that toxic interactions could demotivate and burn out developers~\cite{raman2020stress}, studied incivility in code review~\cite{ferreira2021incivility}, explored large language models for detection~\cite{mishra2024chatgpt}, and studied codes of conduct~\cite{li2021coc}. Domain-specific detectors include ToxiCR for code review comments~\cite{sarker2023toxicr} and ToxiShield, which added real-time detection and rephrasing~\cite{anindya2026toxishield}. All these studies focused on interactions between people.

Sarker et al.~\cite{sarker2025landscape} manually confirmed 532 toxic PR comments from 2,828 GitHub projects. In their data, profanity dominated (58.5\%), and object-directed toxicity was rare (9.2\%). Around agentic PRs, we have found the opposite (52.0\% object-directed toxicity, 16.5\% profanity). Insults have the same share in both studies (17.3\%), but around agentic PRs they are mostly aimed at the agent.

Efat et al.~\cite{efat2026merge} took a first look at toxicity around agentic PRs, based on 38 toxic comments that ToxiCR found among 39,122 comments of the first AIDev release. In their data, profanity and insults were 37\% each, and object-directed toxicity only 5\%.

General sentiment tools performed poorly on developer text~\cite{jongeling2017negative}, and developers' sentiment varied over time and tasks~\cite{islam2016variations}. This led to domain-specific tools, such as SentiStrength-SE, SentiCR, DEVA, and Senti4SD, and their comparison~\cite{novielli2020crossplatform}. Fine-tuned transformers outperformed the earlier tools~\cite{zhang2020transformers}, and still outperformed large language models when enough balanced training data was available~\cite{zhang2025revisiting}. For PR discussions, Coutinho et al.~\cite{coutinho2026llm} showed that some messages were hard to classify and expressed more than one polarity.

Bots could cause noise and friction in PR discussions~\cite{wessel2021disturb}, and BoDeGHa detected bots from repeated comment patterns~\cite{golzadeh2021bodegha}, an idea we have used to remove auto-generated comments. Unlike classic bots, AI agents write free-form text and post through people's accounts. Studies examined the quality of AI-generated code~\cite{clark2024quality}, and the AIDev dataset~\cite{aidev2025dataset} enabled studies of how agentic PRs were used and reviewed~\cite{watanabe2025agentic}, their tasks and acceptance~\cite{rahman2026tasklevel}, silent agentic PRs~\cite{hasan2026quiet}, and security-related agentic PRs~\cite{rabbi2026security}. Other studies examined how agents described their PRs and how reviewers responded~\cite{watanabe2026communicate}, and found that reviewers expressed more neutral or positive emotions toward AI-generated PRs than toward human-written ones~\cite{huang2026morecode}. These studies looked at reviewer sentiment only as one factor among many and on smaller samples.

\textbf{Positioning of our study:} Prior work on toxicity and sentiment focused on interactions among people, and the only study of toxicity around \emph{agentic} PRs~\cite{efat2026merge} rested on only 38 comments detected using a single tool. To the best of our knowledge, this is the first large-scale study of both toxicity and sentiment in 650,638 comments around 269,170 \emph{agentic} PRs detected with two detectors and a full manual review.
\section{Conclusion}\label{sec:conclusion}

This work has characterized how people react to PRs created by six AI coding agents, at two levels: toxicity and sentiment. We have studied 650,638 comments on 269,170 agentic PRs in 6,673 popular GitHub repositories, from AIDev and our own mining up to August 2026. We have confirmed 467 toxic comments by reviewing everything that either of two detectors flags, and we have classified the sentiment of 310,801 cleaned comments with a validated model.

We have found that toxicity around agentic PRs is rare and is mostly a reaction to the work, not to people. Most toxic comments attack the code, the PR, or the tools, and insults are mostly aimed at the agent. Once we compare rates instead of counts, the agents differ only in the extended data, where Cursor, Claude Code, and Copilot PRs attract more toxicity than Codex and Devin PRs, and task types do not differ. From the older to the newer data, toxicity drops for every agent, and much more than ordinary negativity. Per author, experienced developers are slightly more often negative and toxic than Novices. The agents' poor output is the main trigger, but toxicity also has causes that lie outside the agent's code, such as viral pile-ons, frustration with tools, and resentment toward AI as such. Most comments are neutral. Claude Code PRs receive the most negative comments and Copilot PRs the least praise, and task types differ in praise but not in negativity.

These findings should help to improve AI agents, to choose and use them well, and to keep the discussions around them healthy. In future work, we plan to separate the comments of PR authors from those of reviewers, and to compare reactions to agentic PRs with reactions to PRs written by humans.


\section*{CRediT Authorship Contribution Statement}

\textbf{Anwar Hossain Efat:} Conceptualization, Methodology, Software, Data curation, Formal analysis, Investigation, Visualization, Writing -- original draft.
\textbf{Minhaz F. Zibran:} Conceptualization, Methodology, Formal analysis, Investigation, Supervision, Writing -- review \& editing.
\textbf{Md Fazle Rabbi:} Conceptualization, Methodology, Software, Data curation, Investigation, Validation, Writing -- review \& editing.
\textbf{Farjana Z. Eishita:} Conceptualization, Methodology, Investigation, Supervision, Validation, Writing -- review \& editing.

\section*{Declaration of Competing Interest}
The authors declare no competing interests.



\section*{Funding}

This research did not receive any specific grant from funding agencies in the public, commercial, or not-for-profit sectors.

\nolinenumbers
\bibliographystyle{elsarticle-num}
\bibliography{references}

\end{document}